\documentclass[trackchanges,twocolumn]{aastex701}
\usepackage{graphicx}
\usepackage{subcaption}
\usepackage{amsmath}
\usepackage{lipsum}

\usepackage[acronym]{glossaries}
\glsdisablehyper

\makeglossaries
\newacronym{gw}{GW}{gravitational wave}
\newacronym{bbh}{BBH}{binary black hole}
\newacronym{em}{EM}{electromagnetic}
\newacronym{smbh}{SMBH}{supermassive black hole}
\newacronym{agn}{AGN}{active galactic nuclei}
\newacronym{nsc}{NSC}{nuclear stellar cluster}
\newacronym{xg}{XG}{next-generation}
\newacronym{lvk}{LVK}{LIGO-Virgo-KAGRA}

\newcommand{\truedl}{d}
\newcommand{\reddl}{D}
\newcommand{\lensdl}{d_{\rm lens}}
\newcommand{\gwdl}{D_{\rm lens}}
\newcommand{\zg}{z_{\rm g}}
\newcommand{\zr}{z_{\rm r}}

\newcommand{\bayes}{\mathcal{B}_{\rm NSC}^{\rm disk}}
\newcommand{\agn}{\mathcal{H}_{\rm disk}}
\newcommand{\nsc}{\mathcal{H}_{\rm NSC}}
\newcommand{\disk}{R_{\rm disk}}
\newcommand{\rbbh}{r}

\begin{document}

\title{Off by a mile? Identifying lensed gravitational waves from binary black holes in supermassive black hole disks by redshift mismatch}

\author[orcid=0009-0009-3487-5036]{Laura E. Uronen}
\affiliation{Department of Physics, The Chinese University of Hong Kong, Shatin, NT, Hong Kong}
\email[show]{laura.uronen@gmail.com} 

\author[orcid=0000-0003-2888-7152]{Justin Janquart}
 \affiliation{Centre for Cosmology, Particle Physics and Phenomenology - CP3, \\ Université Catholique de Louvain, Louvain-La-Neuve, B-1348, Belgium} 
 \affiliation{Royal Observatory of Belgium, Avenue Circulaire, 3, 1180 Uccle, Belgium}
 \email[]{}

\author[orcid=0000-0002-3887-7137]{Otto A. Hannuksela}
\affiliation{Department of Physics, The Chinese University of Hong Kong, Shatin, NT, Hong Kong}
\email[]{}

\begin{abstract}
Localisation of lensed gravitational waves with multi-messenger lens reconstruction can identify binary black holes formed at the centres of their host galaxies. 
We show that for a gravitational wave event localised to the centre of their host galaxies, we can identify binaries formed in supermassive black hole disks using the relativistic and gravitational redshift caused by proximity to the central black hole. 
Thus for lensed binary black holes localised to galactic centres, the luminosity distance information of a gravitational-wave event can determine the formation channel of binaries formed in migration traps up to $\rbbh \sim \mathcal{O}(100)R_S$ independently of population synthesis models. Next-generation detectors will allow us to identify lensed binary black hole mergers close to central supermassive black holes, and thus disentangle formation channels through direct localisation.
\end{abstract}

\keywords{\uat{Galaxies}{573} --- \uat{Black hole physics}{159} --- \uat{High Energy astrophysics}{739} --- \uat{Gravitational Waves}{678}}

\section{Introduction}

Lensed \glspl{gw} allow us to combine \gls{em} information of lensed galaxies with the \gls{gw} time delay and magnification to identify which host galaxy the \gls{gw} originated from~\citep{Hannuksela2020,Wempe2024,Uronen2025,Uronen2026Joint}. With the host identification, localisation of the \gls{bbh} in the source plane becomes possible~\citep{Hannuksela2020,Wempe2024,Uronen2025}, and allows the direct association of \glspl{bbh} with their formation environments, specifically, galactic centres~\citep{Uronen2026Associating}. However, this localisation alone is not enough to uniquely determine whether a \gls{bbh} at the centre of its host galaxy was formed inside the \gls{nsc} or the accretion disk of a \gls{smbh} at the centre of the galaxy. Both of these environments are expected to be capable of explaining the formation of \gls{gw} events that cannot be reproduced with standard stellar evolution theory, and localisation on its own cannot disentangle them~\citep{Mapelli2021BinaryNOW}.

A \gls{bbh} in the disk of an \gls{smbh} gains additional  redshifts from the gravitational potential of the \gls{smbh} and relativistic velocity beaming, and for a \gls{bbh} close to the \gls{smbh}, may cause a discrepancy between the luminosity distance of the host galaxy---inferred from the spectroscopic redshift of its gas component---and the luminosity distance posterior of the \gls{gw} event~\citep{Chen2019,Ning2021, Vijaykumar2022,Torres2023,Morton2023,Kumar2026}. Therefore, as the localisation and association can be computed via the lensed time delays and magnification ratios of the \gls{gw} event, adding the luminosity distance information independently from the \gls{gw} event may allow us to identify \glspl{bbh} that merge close to the \gls{smbh}.

We show that these mismatches are detectable and can be used to identify a \gls{bbh} as having formed in the disk of the \gls{smbh} at $\sim 10$ Schwarzschild radii ($R_S$) from the \gls{smbh} with \gls{lvk}-like sensitivities~\citep{ligoref,virgoref,LVK2018,kagraref}, and at more than $100R_S$ for representative \gls{xg}-like sensitivities~\citep[Einstein Telescope and Cosmic Explorer, ][]{etref,etref2,ceref,ceref2}, independently from \gls{bbh} population synthesis models.

\section{Methods}

Throughout the following computations, we refer to the unlensed, cosmologically redshifted luminosity distance of the host galaxy as $\truedl$, and the lensed effective luminosity distance of the host galaxy as $\lensdl$. For the \gls{bbh}, we define the unlensed luminosity distance---redshifted by the effect of the \gls{smbh}---as $\reddl$, and the final, lensed effective luminosity distance of the \gls{smbh}-redshifted \gls{gw} as $\gwdl$. We define $\rbbh$ as the radial distance of the \gls{bbh} from the \gls{smbh} in units of $R_S$, and the subsequent analysis is independent of the \gls{smbh} size. The outer radius of the \gls{smbh} disk is defined as $\disk$, also in units of $R_S$.

\subsection{Model}

For a \gls{bbh} embedded in the disk of an \gls{smbh}, the effective luminosity distance of the \gls{gw} is given by~\citep{Chen2019,Ning2021,Vijaykumar2022}

\begin{align}
    \reddl = (1+\zr)(1+\zg)\truedl,
\end{align}

with gravitational and relativistic redshifts,

\begin{align}
    \zg &= \frac{1}{\sqrt{1 - \rbbh^{-1}}}-1, \\
    \zr &= \gamma(1 - v\cos(\theta)) -1,
\end{align}

where $\gamma, v, \theta$ are the Lorentz factor, velocity, and the velocity viewing angle respectively.\footnote{The precise relation of the observed luminosity distance is debated in the literature. ~\citet{Torres2023,Morton2023,Kumar2026} find an additional factor of $(1 + \zr)$, arising from a velocity-dependent aberration of \glspl{gw} affecting the observed amplitude, but~\citet{Bonvin2023} find no effect by this aberration on the source luminosity distance. As such, we do not employ the squared factor, resulting in a smaller difference between the observed luminosity distances and providing thus conservative bounds on our results. 
} For simplicity, we use the same circular orbital velocity $v$ (non-spinning \gls{smbh}) as in \cite{Morton2023}---we discuss this choice further later on.

\begin{figure}
    \centering
    \includegraphics[width=\linewidth]{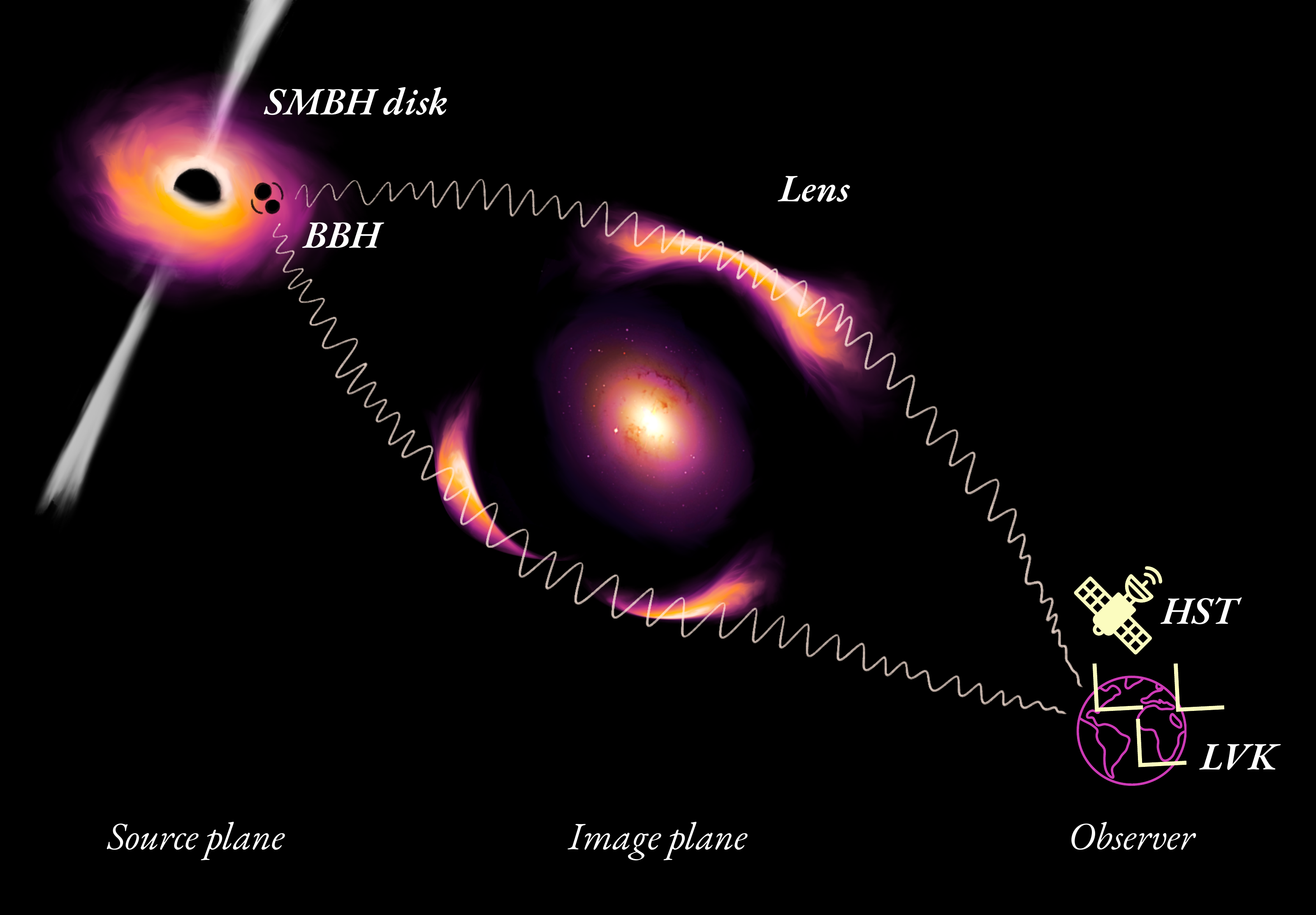}
    \caption{Schematic of a lensed active galactic nucleus with a \gls{bbh} inside the disk. The \glspl{gw} and host galaxy's light are both lensed by the same system, but due to the proximity of the \gls{bbh} to the \gls{smbh}, the inferred luminosity distance measurements will carry a mismatch. We use this mismatch to determine when a centrally localised \gls{bbh} comes from the disk of an \gls{smbh}.}
    \label{fig:illustration}
\end{figure}

Lensing causes an additional magnification factor to the luminosity distance. 
For a given image $i$:

\begin{align}
    d_{\rm lens, i} = \truedl/\sqrt{\mu_i}\,,
\end{align}

where $\mu_i$ is the magnification of that image. As the effective luminosity distance of each subsequent \gls{gw} image $k$ can be parametrised in terms of the product of the effective luminosity distance of the first image and the relative magnification between images $i,k$, we drop the subscript $i$ and use the effective luminosity distance of the first \gls{gw} image.

The best-constrained galactic-centre localisations in \citet{Uronen2026Associating} are $r \sim \mathcal{O}(10)$pc, larger than any singular \gls{smbh} disk. As these localisations are constrained mainly by time delays---which have significantly smaller measurement uncertainties than magnifications---and are dominated by lens modelling uncertainties, the difference in lensing magnification between the \gls{bbh} and \gls{smbh} arising from their spatial separation inside the disk will be negligible compared to these uncertainties. We therefore assume that $\mu_{\rm GW} \sim \mu_{\rm SMBH}$\footnote{In a large \gls{smbh} disk with $R_S \sim 10^{-4}$ pc at $z=1$, the observed spatial shift in the sky of a \gls{bbh} at $1000R_S$ is $\mathcal{O}(10^{-5})$ arcsec, orders of magnitude smaller than the localisation uncertainties.}, and thus the complete, redshifted, lensed, effective luminosity distance resulting from the \gls{gw} is

\begin{align}
    \gwdl &\sim (1+\zr)(1+\zg)\lensdl.
\end{align}


\begin{figure*}
\centering
  \includegraphics[width=\linewidth]{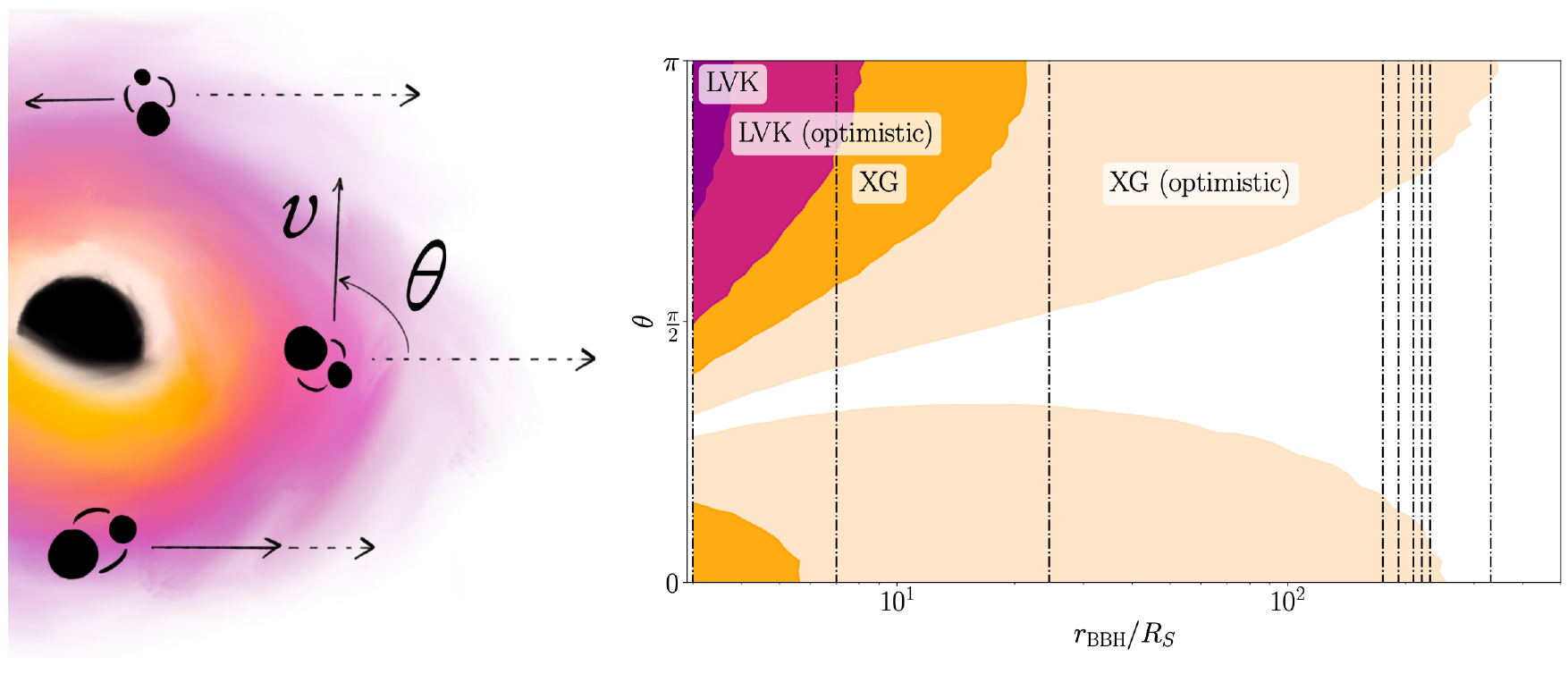}
\caption{Contours of the radii $\rbbh$ at which the redshift mismatch becomes detectable ($\log_{10}\bayes \geq 2$, \textit{right}), with a schematic representation (\textit{left}) of the observed system configurations for different line-of-sight angles $\theta$ between the \gls{bbh} velocity $v$ and the observer. The contours are shown for different measurement uncertainties of the \gls{gw} effective luminosity distance posterior, with representative sensitivity values for LVK-typical ($\sigma_d = 20\%$, no detection), LVK-optimistic ($\sigma_d = 10\%$, magenta), \gls{xg}-typical ($\sigma_d = 5\%$, orange) and \gls{xg}-optimistic ($\sigma_d = 1\%$, beige) detectors. For reference, we show in black dotted lines some migration trap positions, based on values made with \textsc{pagn}~\citep{pagn} from the \citet{Sirko2003} and \citet{thompson2005} models 
as well as values cited in \citet{bellovary2016,peng2021}.}
\label{fig:results}
\end{figure*}

\subsection{Hypotheses}

For a \gls{gw} associated with the galactic centre, we consider two competing formation hypotheses: dynamical formation in an \gls{nsc} and formation within an \gls{smbh} disk.

Under the \gls{nsc} hypothesis, we assume that the \gls{bbh} is sufficiently far from the \gls{smbh} that the relativistic and gravitational redshift effects are negligible. The \gls{gw}-inferred effective luminosity distance is therefore expected to be generally consistent with the luminosity distance inferred from the spectroscopic redshift of the host galaxy. 
We therefore model the NSC hypothesis as $r>\disk$, where $\disk$ is taken to extend beyond the region in which an appreciable \gls{smbh}-induced redshift is expected. 

Under the \gls{smbh} disk hypothesis, the \gls{bbh} is formed within the disk, $r<\disk$, where the resulting gravitational redshift will cause a mismatch between the two inferred luminosity distances. However, the effect decreases with the radius of the \gls{bbh} from the \gls{smbh}, and we thus seek to determine the detectability limits of this discrepancy. 

We compute the Bayes' factor for the two hypotheses: 

\begin{align}
    \bayes = \frac{p(d|\agn)}{p(d|\nsc)} = \frac{\int p(d|r,\theta) p(r,\theta|\agn) dr d\theta}{\int p(d|r, \theta) p(r, \theta|\nsc) dr d\theta},
\end{align}

\noindent where we have incorporated the hypothesis terms as conditions on the maximal or minimal radius of the prior. We can therefore perform the inference over the above hypotheses, over a range of \gls{bbh} positions in the disk $r$ and line-of-sight angles $\theta$. 

We perform the inference independent of population synthesis models or disk models with uniform grids of 50x50 values in $\rbbh$ and $\theta$ and four different luminosity distance uncertainties (Table~\ref{tab:priors}). The choices of uncertainty reflect sensitivities representative of \gls{lvk} detectors \citep[$10\%$ and $20\%$,][]{LVK2018} and \gls{xg} detectors \citep[$1\%$ and $5\%$,][]{Zhao2018}. Inference is done with nested sampling using \textsc{PyMultiNest} \citep{Feroz_2009}, with 1000 live points, a sampling efficiency of 0.1, and an evidence tolerance of 0.1.

\begin{table}
    \centering
    \begin{tabular}{lrr}
        Parameter & Prior & Truth values \\
        \toprule
        $\rbbh$ ($\agn$) & $\log\mathcal{U}(0.1,10^3)R_S$ & \texttt{logspace}$[3R_S, 10^3R_S]$ \\
        $\rbbh$ ($\nsc$) & $\mathcal{U}(10^3,5\times10^4) R_S$ & $-$ \\
        $\theta$ & $\mathcal{U}(-\pi,\pi)$ & \texttt{linspace}$[-\pi,\pi]$\\
        $\sigma_D$ & $-$ & $[1\%,5\%,10\%,20\%]$\\
    \hline
    \end{tabular}
    \caption{Priors and truth grids used for the analysis. We impose model-agnostic priors on the position of the \gls{bbh}. We set the outer radius of the \gls{smbh} disk to $10^3R_S$, well beyond the radius at which the \gls{smbh}-induced distance mismatch becomes distinguishable given the adopted luminosity-distance uncertainties.}
    \label{tab:priors}
\end{table}
\section{Discussion}

With \glspl{bbh} localised to the galactic centre and strongly associated with central formation channels \citep{Uronen2026Associating}, \glspl{bbh} formed in the \gls{smbh} disk are detectable with $\log_{10}\bayes \geq 2$ even for current detector networks with favourable angular configurations ($\theta > \pi/2$) and small uncertainties up to migration traps just under $\rbbh \sim 10R_S$. For \gls{xg} configurations, typical sensitivities ($\sim 5\%$) will typically find most \gls{bbh} at $r \sim 10R_S$, but possibly reach even up to $\rbbh ~\sim 200 R_S$ (Figure~\ref{fig:results}). 

\begin{table}
    \centering
    \begin{tabular}{lcc}
        $\log_{10}\bayes$ & $r_{\rm outer}$, LVK-like $(R_S)$ & $r_{\rm outer}$, XG-like $(R_S)$\\
        \toprule
        1 & 9.8 & 490.0 \\
        2 & 7.7 & 344.0 \\
        3 & 6.1 & 241.1 \\
        5 & 5.4 & 150.0 \\
    \hline
    \end{tabular}
    \caption{Outer detection radii for different Bayes factor thresholds for the most optimistic sensitivity regimes (LVK, $\sigma_D = 10\%$, XG, $\sigma_D=1\%$).}
    \label{tab:bf}
\end{table}

Additionally, we examined how the results change under different detection thresholds (Table~\ref{tab:bf}). While the results strongly depend on the sensitivity of the detectors, the differences caused by the choice of threshold are far smaller as the redshift mismatch rises dramatically (up to a factor of $\sim 2$) and thus detectability depends almost exclusively on the constraining power of the \gls{gw} posterior.

With current detector networks, while such a detection could be plausible following successful lensed localisation of the \gls{gw} event, the typical posterior widths of LVK events limits detection mainly to favourably positioned ($\theta > \pi/2$) systems. However, with \gls{xg}-like sensitivities and in particular with the highest sensitivities reflective of networks like a combination of Einstein Telescope and Cosmic Explorer, nearly all \glspl{bbh} with $100R_S$ of an \gls{smbh} become detectable. As such, with \gls{xg} detectors and the expectation of a large number of lensed \glspl{gw}, a fraction localised to galactic centres would allow us to place constraints on the fraction of \glspl{bbh} formed in the disks of \gls{smbh}. Furthermore, incorporating this inference into the full localisation framework outlined in \citet{Uronen2026Joint} and used in \citet{Uronen2026Associating} could determine whether the combined time delay, magnification, and luminosity distance information might directly determine of the formation channel against other backgrounds in \gls{smbh}-disk formation scenarios.

The proposed distance-mismatch test does not require a specific model for disks or binary migration. The observable follows directly from the relativistic and gravitational redshifts experienced by a binary orbiting the central \gls{smbh}. \gls{smbh} disk models enter only when relating the binary's orbital radius and velocity to particular formation sites, such as migration traps. Consequently, changing the disk model can alter the specific detectability radii, but does not change the underlying discriminating evidence provided by the redshift-mismatch between \gls{gw} luminosity distance and the galactic luminosity distance derived from spectroscopic redshifts. Eccentric orbits or otherwise \gls{smbh} and disk models predicting larger orbital velocities with effects like frame-dragging may in fact produce larger relativistic shifts and therefore increase the redshift mismatch and detection potential. 

In this study, we have taken into account only a singular luminosity distance measurement as a conservative boundary for detectability. A localised, lensed \glspl{gw} require at minimum two or more images, the additional images can be further used to constrain and strengthen the discrimination between the two hypotheses. We have also used a simple model to identify the feasibility and possible range of observable effects, but a larger study would allow the identification of population-level effects. Accounting for alternative \gls{smbh} and disk models is necessary to assess detectability of this phenomenon under a range of realistic models, and accounting for a wider range of galactic inclinations and potential self-lensing effects from behind the \gls{smbh} should be done to examine the full range of detectability and the possibility of false positives, or false negatives. Furthermore, we have assumed that the line-of-sight acceleration experienced by \glspl{bbh} inside an \gls{nsc} is negligible compared to that induced by the \gls{smbh}. A more comprehensive study could incorporate potential line-of-sight accelerations expected from the gravitational potential of the \gls{nsc} and multiple-body interactions within it. 

\begin{acknowledgments}
We thank Jason Poon for useful discussions on the model used in the study. LEU is supported by the Hong Kong PhD Fellowship Scheme (HKPFS) from the Hong Kong Research Grants Council (RGC). LEU and OAH acknowledge support by grants from the Research Grants Council of Hong Kong (Project No. CUHK 14304622, 14307923, and 14307724), the start-up grant from the Chinese University of Hong Kong, and the Direct Grant for Research from the Research Committee of The Chinese University of Hong Kong. JJ acknowledges support from the
Fonds de la Recherche Scientifique (F.R.S.-FNRS) and  the Royal Observatory of Belgium.
\end{acknowledgments}

\begin{contribution}
All authors contributed to the scientific conception and discussion of the study. LEU ran the analysis, processed the results, and wrote the first draft of the paper. All authors contributed to editing and the scientific interpretation of the results. All authors approved the final draft.

\end{contribution}

\bibliography{sample701}{}
\bibliographystyle{aasjournalv7}

\end{document}